\documentclass[conference]{IEEEtran}
\IEEEoverridecommandlockouts
\usepackage{cite}
\usepackage{makecell}
\usepackage{amsmath,amssymb,amsfonts}
\usepackage{algorithm}
\usepackage{algpseudocode}
\usepackage{subfig}
\usepackage{graphicx}
\usepackage{textcomp}
\usepackage{soul}
\usepackage{xcolor}
\usepackage{colortbl}
\usepackage{multirow}
\usepackage{stfloats}
\usepackage{soul}
\sethlcolor{yellow}
\usepackage{siunitx}
\usepackage[nolist]{acronym}
    
 \usepackage{bm}

\newcommand{\real} {\mathbb{R}}          

\newcommand{\ma}  [1]{ \bm{#1} } 

\begin{acronym}

    \acro{C-ITS}{cooperative intelligent transportation system}
    \acro{RBF}{radial basis function}
    \acro{ANN}{artificial neural network}
\acro{GRU}{gated recurrent unit}
\acro{RNN}{Recurrent neural network}
\acro{Bi-RNN}{bi-directional recurrent neural network}
\acro{Bi}{bi-directional}
\acro{FNN}{Feed-forward Neural Network}
    \acro{CNN}{convolutional neural network}
    \acro{TS-ChannelNet}{Temporal spectral ChannelNet}
    \acro{TDR}{transmission data rate}
    \acro{LSTM}{long short-term memory}
    \acro{ALS}{Accurate LS}
    \acro{SLS}{simple LS}
    \acro{LRP}{Layer-wise Relevance Propagation}
    \acro{XAI}{explainable artificial intelligence}
    \acro{ChannelNet}{channel network}
    \acro{ADD-TT}{average decision-directed with time truncation}
    \acro{WI}{weighted interpolation}
    \acro{DD}{decision-directed}
    \acro{SR-ConvLSTM}{super-resolution convolutional long short-term memory}
    \acro{SR-CNN}{super resolution CNN}
    \acro{DN-CNN}{denoising CNN}
    \acro{V2V}{vehicle-to-vehicle}
    \acro{V2I}{vehicle-to-infrastructure}
    \acro{VTV}{vehicle-to-vehicle}
    \acro{RTV}{roadside-to-vehicle}
    \acro{DPA}{data-pilot aided}
    \acro{STA}{spectral temporal averaging}
    \acro{M-STA}{modified STA}
    \acro{LMMSE}{linear minimum mean-squared error}
    \acro{M-CDP}{modified CDP}
    \acro{M-TRFI}{modified TRFI}
    \acro{SNR}{signal-to-noise ratio}
    \acro{CDP}{Constructed data pilots}
    \acro{DFT}{discrete Fourier transform}
    \acro{T-DFT}{truncated discrete Fourier transform}
    \acro{TA-MDFT}{temporal averaging M-DFT}
    \acro{TA-DFT}{TA-DFT}
    \acro{STS}{short training symbols}
    \acro{LTS}{long training symbols}
    \acro{SS}{signal symbol}
    \acro{TDL}{tapped delay line}
    \acro{TRFI}{time domain reliable test frequency domain interpolation}
    \acro{SBS}{symbol-by-symbol}
    \acro{FBF}{frame-by-frame}
    \acro{MMSE-VP}{minimum mean square error using virtual pilots}
    \acro{DL}{Deep Learning}
    \acro{AE-DNN}{auto-encoder deep neural network}
    \acro{DNN}{deep neural networks} 
    \acro{ISI}{inter-symbol-interference}

    \acro{LS}{least square}
    \acro{RS}{reliable subcarriers}
    \acro{URS}{unreliable subcarriers}
    \acro{SRNN}{Simple RNN}
    \acro{SoA}{state of the art}
    \acro{NMSE}{normalized mean-squared error}
	\acro{RSU}{road side unit}
	\acro{AE}{auto-encoder}
    \acro{CP}{cyclic prefix}
\acro{PLCP}{physical layer convergence protocol}
\acro{MSE}{mean squared error}

\acro{TRAVEL}{\textbf{Trustworthy and Reliable Artificial Intelligence for Vehicular Networks }}
\acro{JCESD}{Joint Channel Estimation and Signal Detection}
\acro{XAI}{eXplainable Artificial Intelligence}
\acro{AI}{Artificial Intelligence }
\acro{PHY}{Physical}
\acro{ANR}{French National Research Agenc}
\acro{V2X}{Vehicle-to-Everything }
\acro{E2E}{End-to-End}
\acro{DL}{Deep Learning}
\acro{NR}{New Radio}
\acro{B5G}{Beyond-5G} 
\acro{SNR}{Signal-to-Noise Ratio }
\acro{LMMSE}{Linear Minimum Mean Square Error}
\acro{MIMO-OFDM}{Multiple-Input Multiple-Output Orthogonal Frequency-Division Multiplexing}
\acro{CSI}{Channel State Information}
\acro{CNN}{Convolutional Neural Network}
\acro{ATLAS}{AI-Native Receiver Test and Measurement leveraging AI-Guided Search}
\acro{CAM}{Class Activation Map}
\acro{OFDM}{Orthogonal Frequency-Division Multiplexing}
\acro{DMRS}{DeModulation Reference Signal}
\acro{BCE}{Binary Cross-Entropy}
\acro{BER}{Bit Error Rate}
\acro{LLR}{Log-Likelihood Ratio}
\acro{DNNs}{Deep Neural Networks}
  \acro{FFT}{Fast Fourier Transform}
  \acro{ZF}{Zero Forcing}
  \acro{ML}{Maximum Likelihood}
  \acro{SD}{Sphere Decoding}
  \acro{MMSE}{Minimum Mean Squared Error}
  \acro{PUSCH}{Physical Uplink Shared Channel}
  \acro{AWGN}{Additive White Gaussian Noise}
  \acro{SISO}{Single Input Single Output}
  \acro{PRBs}{Physical Resource Blocks}
  \acro{QAM}{Quadirature Amplitiude Modulation}
  \acro{QPSK}{Quadirature Phase Shift Keying}
  \acro{CDL}{Clustered Delay Line }
  \acro{TDL}{Tapped Delay Line }
  \acro{FLOPs}{Floating Point Operations per second}
\end{acronym}

\usepackage{xcolor}
\usepackage{soul}
\sethlcolor{yellow}
\usepackage{subcaption}
\definecolor{brightyellow}{RGB}{255,210,0}
\def\BibTeX{{\rm B\kern-.05em{\sc i\kern-.025em b}\kern-.08em
    T\kern-.1667em\lower.7ex\hbox{E}\kern-.125emX}}

\begin{document}

\title{X-CEED: eXplainable CAM-based Entropy framework for joint Estimation and Detection}

\author{\IEEEauthorblockA{Yibeltal Abebaw Molla\IEEEauthorrefmark{1}, Abdul Karim Gizzini\IEEEauthorrefmark{2},
Yahia Medjahdi\IEEEauthorrefmark{1}, Ahmed Meddahi\IEEEauthorrefmark{1}
}

\IEEEauthorblockA{\IEEEauthorrefmark{1}IMT Nord Europe, Institut Mines T\'el\'ecom, Centre for Digital Systems, F-59653 Villeneuve d’Ascq, France. \\
\IEEEauthorrefmark{2}University of Paris-Est Créteil (UPEC), LISSI/TincNET, F-94400, Vitry-sur-Seine, France.\\
Email: \{yibeltal.molla, yahia.medjahdi, ahmed.meddahi\} @imt-nord-europe.fr, abdul-karim.gizzini@u-pec.fr}}

\makeatletter
\newcommand{\linebreakand}{%
  \end{@IEEEauthorhalign}
  \hfill\mbox{}\par
  \mbox{}\hfill\begin{@IEEEauthorhalign}
}

\markboth{Journal of \LaTeX\ Class Files,~Vol.~14, No.~8, August~2026}%
{Shell \MakeLowercase{\textit{et al.}}: Bare Demo of IEEEtran.cls for IEEE Journals}
\maketitle
\thispagestyle{empty}
\pagestyle{empty}
\begin{abstract}
%
Deep Learning (DL) has emerged as a promising paradigm for wireless receivers, enabling Joint Channel Estimation and Signal Detection (JCESD) with superior performance over conventional methods. However, their black-box nature and high computational complexity hinder transparency, reliability, and practical deployment. To bridge this gap, we introduce X-CEED, an Entropy-CAM-based explainable artificial intelligence (XAI) framework. By integrating Shannon entropy measure, X-CEED effectively suppresses noisy and low-informative inputs, kernels, and layers while isolating critical decision-making features. The results reveal that DL-based JCESD reliably leverages pilot symbols to extract high-level representations from data symbols for Log-Likelihood Ratio (LLR) estimation. Furthermore, these explanations guide an XAI-assisted structural optimization process to efficiently compress the employed architecture. Experimental results demonstrate that X-CEED reduces the computational complexity of DenseNet and DeepRx JCESD models by 70.13\% and 86.34\%, respectively, while fully preserving bit error rate (BER) performance. These findings establish X-CEED as an interpretable and complexity-efficient solution for reliable DL-based physical-layer design.
\end{abstract}

\section{Introduction}

\ac{AI} serves as the foundational architectural pillar for next-generation 6G wireless communication networks~\cite{ref_6G}. Within this native AI architecture, Deep Learning (DL) models are employed in the \ac{PHY} layer to support the stringent data rate and ultra-low latency demands of mission-critical applications~\cite{ref_nativeAI}. To satisfy these demands, a reliable and low-complexity receiver design is a must. Channel estimation and signal detection are two main tasks impacting the receiver design in wireless communications~\cite{ju2024comparative}. Classical detection algorithms~\cite{ju2024comparative}, such as {\ac{ZF}} and {\ac{LMMSE},} need perfect {\ac{CSI}} to perform very well signal detection \cite{ju2024comparative}. However, perfect {\ac{CSI}} is not available in practical scenarios. 
Although estimation techniques such as \ac{LS} and {\ac{MMSE}} are employed to reconstruct CSI \cite{10.1561/2000000093}, their performance degrades under limited sparse allocated pilots, high Doppler shifts, and the lack of precise a priori channel and noise statistics. Consequently, this leads to reduced reliability and degraded system performance. To bypass this performance degradation of classical schemes, DL-based schemes have been widely adopted to perform \ac{JCESD} simultaneously~\cite{wang2025fast, hashempoor2025deep,honkala2021deeprx,ju2024comparative}. However, their black-box nature and high computational complexity limit their trustworthy and efficient deployment in latency-critical applications~\cite{ras2022explainable,samek2017explainable}.

To address this limitation, \cite{tuononen2025interpreting} proposed an interpretability framework for DL-based JCESD models, mainly DeepRx~\cite{honkala2021deeprx}, to analyze {\ac{SNR}}-related information encoded within the network. It employs a secondary explainer model to estimate the mutual information between the DeepRx internal activations and \ac{SNR}. This provides both global and local interpretability with respect to \ac{SNR}. However, the interpretability provided by this framework is aimed at analyzing {\ac{SNR}}-related information within the internal layers and kernels of the DeepRx model, rather than directly explaining the receiver's decision, which is its \ac{LLR} predictions. We note that, incorporating a supervised explainer model adds to the overall computational burden of the framework. Moreover, the evaluation in \cite{tuononen2025interpreting} is limited to {\ac{SNR}} interpretation, while Doppler shift and delay spread effects are not considered. 

In \cite{belgiovine2025atlas}, the \ac{ATLAS} framework was proposed to evaluate native-{\ac{AI}} wireless receivers using a gradient-guided search strategy instead of an exhaustive grid-based search approach. It identifies channel parameters under which neural receivers underperform compared to conventional receivers. The framework is an adaptive and differentiable testing methodology that efficiently identifies failure scenarios in the \ac{DL}-based \ac{JCESD} model. However, the interpretability and computational complexity optimization of the employed models were not thoroughly investigated. 

To tackle the limitations of recent \ac{XAI} frameworks, we propose X-CEED, an eXplainable \ac{CAM}-based Entropy
framework for \ac{JCESD}. X-CEED is a perturbation-based \ac{XAI} framework that aims to filter the relevant \ac{DL}-based {\ac{JCESD}} model parameters via the entropy uncertainty measure. This provides better interpretability-performance-complexity trade-offs for the receiver design. Unlike existing approaches, X-CEED provides direct model interpretability without requiring a supervised explainer model or a differentiable search process. The proposed X-CEED framework ensures the trustworthiness of {\ac{DL}}-based {\ac{JCESD}} models by identifying the relevant inputs. Furthermore, it enables complexity reduction by pruning redundant structural components, i.e., architectural layers and kernels, ensuring that the \ac{BER} and throughput performance of the classical \ac{DL}-based \ac{JCESD} models are fully preserved.

The rest of this paper is organized as follows. The system model and the conventional JCESD are presented in Section II. The recent DL-based JCESD schemes are reviewed in Section III. The proposed X-CEED framework is explained in Section IV. Experimental results are given in Section V. Finally, Section VI concludes the paper.

\section{System Model}

We consider an {\ac{OFDM}} \ac{SISO} 5G-compliant \ac{PUSCH} system. Let $\bm{x}_i$ denote the $i$-th transmitted frequency-domain symbol, which is  expressed as follows: 

\begin{equation}
\bm{x}_i[k] =
\begin{cases}
\bm{x}_{i,d}[k], & k \in \mathcal{K}_{d}, \\
\bm{x}_{i,p}[k], & k \in \mathcal{K}_{p},
\end{cases}
\end{equation}
where $\bm{x}_{i,d} \in \mathbb{C}^{{K}_{d} \times 1}$ and $\bm{x}_{i,p} \in \mathbb{C}^{{K}_{p} \times 1}$ denote the subcarriers allocated to data transmission and \ac{DMRS} symbols, respectively. The total set of active subcarriers is $\mathcal{K} = \mathcal{K}_d \cup \mathcal{K}_p$.
The $i$-th received frequency-domain \ac{OFDM} symbol, $\bm{y}_{i}[k]$, is expressed as:

\begin{equation}
    \bm{y}_{i}[k] = \bm{x}_{i}[k]\bm{h}_{i}[k] + \bm{n}_{i}[k],  k \in \mathcal{K},
\end{equation}
where, $\bm{h}_{i} \in \mathbb{C}^{{K} \times 1}$ denotes the frequency-domain response of the doubly selective channel associated with the $i$-th \ac{OFDM} symbol. $\bm{n}_{i} \in \mathbb{C}^{{K} \times 1}$ represents the \ac{AWGN}.

\begin{figure*}
    \centering
\includegraphics[width=0.99\linewidth]{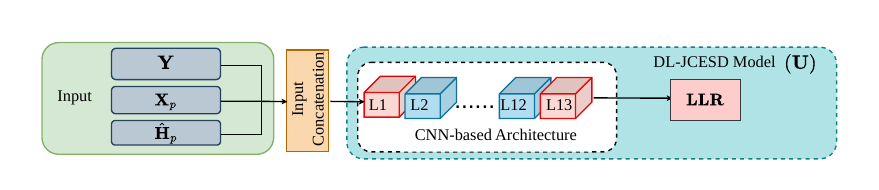}
    \caption{System Model for \ac{DL}-based \ac{JCESD}.}
    \label{fig:placeholder}
\end{figure*}

In conventional {\ac{JCESD}}, the channel is first estimated from the received \ac{DMRS} symbols, where {\ac{LS}} channel estimation is employed as follows:

\begin{equation}
    \hat{\bm{h}}_{i,p}[k]   =  \frac{\bm{y}_{i,p}[k] }{\bm{x}_{i,p}[k] },~~~ k \in \mathcal{K}_{p}.
\end{equation}

The channel response over the data subcarriers is obtained by interpolating the pilot-based channel estimates and is denoted by $\bm{\hat{h}}_{i} \in \mathbb{C}^{{K_p} \times 1}$. Then, the {\ac{LMMSE}} detector recovers the transmitted signal as follows:

\begin{equation}
     \hat{\bm{x}}_{i,d} =
    \Big(\hat{\bm{h}}_{i}^H \hat{\bm{h}}_{i} + \hat{\sigma}_{n}^2\bm{I}\Big)^{-1}\hat{\bm{h}}_{i}^H{\bm{y}_{i,d}}, k \in \mathcal{K}_{d},
\end{equation}
where $\ma{I}$ is a $1\times 1$ identity matrix and $(.)^H$ denotes the Hermitian transpose. The equalized symbols are converted into \ac{LLR} for bit detection and defined as follows:
\begin{equation}
    {L}_{i,d,j} = log \left( \frac{p(c_j = 0 \mid \hat{\bm{x}}_{i,d})} {p(c_j = 1 \mid \hat{\bm{x}}_{i,d})} \right),
\end{equation}
where $p(c_j = b \mid \hat{\bm{x}}_{i,d})$ is the conditional probability that the transmitted bit $c_j$ is  $b \in\{0,1\}$ given $\hat{\bm{x}}_{i,d}$,  and  $j=0,\ldots,B-1$ and $B$ denote the number of bits per symbol. The performance of conventional {\ac{JCESD}} degrades under sparse pilot configurations, high Doppler shifts, and low {\acp{SNR}}, making it less suitable for high mobility scenarios\cite{ju2024comparative} and \cite{honkala2021deeprx}.

\section{DL-based JCESD Schemes}

To overcome the limitations of conventional {\ac{JCESD}} schemes, {\ac{DL}}-based frameworks have been proposed~ \cite{honkala2021deeprx,ju2024comparative}. These frameworks act as data-driven receivers that perform {\ac{JCESD}} by exploiting the received signal, DMRS symbols, and the raw estimated channel at the DMRS position.

The DeepRx receiver~\cite{honkala2021deeprx} employs a {\ac{CNN}}-based architecture for \ac{JCESD}, achieving comparable performance to {\ac{LMMSE}} detection under perfect CSI. However, this performance comes at the cost of high computational complexity. To reduce the complexity of the DeepRx receiver while maintaining the overall performance, a DenseNet-based {\ac{JCESD}} was proposed in ~\cite{ju2024comparative}. Nevertheless, its complexity reduction relies mainly on architectural empirical modifications rather than systematically optimizing the architecture based on informative features.


As shown in Figure 1, the input to {\ac{DL}}-based {\ac{JCESD}} consists of the received signal grid $\bm{Y} \in \mathbb{C}^{ T \times K}$, which is constructed from (2), the DMRS symbols $\bm{X}_p \in \mathbb{C}^{T \times K}$ constructed from  (1), and the raw estimated {\ac{LS}} channel estimate at the DMRS symbols denoted by $\hat{\bm{H}}_p \in \mathbb{C}^{ T \times K}$ also construcrted from (3). These components are stacked and transformed into a real-valued input tensor $\bm{Z}\in\real^{T\times K\times 2J}$, where T, K, and J denote the number of {\ac{OFDM}} symbols, data subcarriers, and input components of the DL-based JCESD model, respectively.

The employed DL model performs bit detection as a binary classification task, producing bit-wise \ac{LLR} $\ma{L}\in\real^{T\times K\times B}$. where $B$ is the number of bits per symbol. The network is trained using the \ac{BCE} loss function denoted by $ \mathcal{\hat{L}}$ and defined as follows:
\begin{equation}
\begin{aligned}
 \mathcal{\hat{L}}
=
-\frac{1}{N}
\sum_{i = 0}^{T}
\sum_{d=0}^{K}
\sum_{j=0}^{B-1}
b_{idj}\log(\hat{b}_{idj})
+
(1-b_{idj})\log(1-\hat{b}_{idj}),  
\end{aligned}
\end{equation}
where, $N= KTB$ and $\hat{b}_{idj}$ denotes the probability estimate that bit $b_{idj}$ is 1, and it can be derived by applying the sigmoid function, such that $\hat{b}_{idj} = \text{Sigmoid}(\text{L}_{idj})$.

Despite their superior performance, {\ac{DL}}-based {\ac{JCESD}} receivers are often regarded as black-box systems due to their limited interpretability. Moreover, their high computational complexity hinders their practical deployment in latency-critical applications~\cite{ras2022explainable,samek2017explainable}.
{\ac{XAI}} addresses this challenge by enhancing the transparency and interpretability of the employed {\ac{DL}} models. This enables a better understanding of model behavior, as well as exploiting \ac{XAI} to design computationally efficient architectures while maintaining reliable receiver performance.

\section{Proposed X-CEED Framework}

Among CAM {\ac{XAI}} frameworks for {\acp{CNN}}, Score-{\ac{CAM}} \cite{wang2020score} is widely used for interpreting the model decision. Score-\ac{CAM} is a perturbation-based XAI scheme that weights the activation maps based on their contribution to the model prediction. However, it does not consider the model uncertainty. This impacts the efficiency of identifying relevant model features contributing to its final decisions.
In this context, the proposed X-CEED framework incorporates an entropy-based parameter filtering strategy that emphasizes reliable and efficient relevant feature selection methodology.

\begin{figure*}
    \centering
\includegraphics[width=1\linewidth]{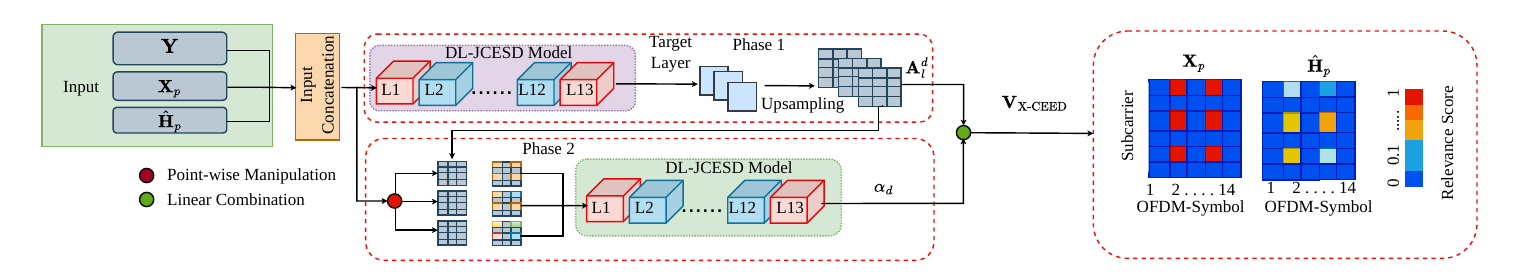}
    \caption{The proposed X-CEED framework.}
    \label{fig:placeholder}
\end{figure*}

\subsection{The Proposed X-CEED Methodology}

The proposed X-CEED framework provides a layer-wise interpretability level for DL-based JCESD models through a two-phase process, as shown in Figure 2, in phase $1$, the activation maps of the selected convolution layer are extracted, normalized, and upsampled to the input resolution. In phase $2$, the model input is perturbed by each activation map. After that, the perturbed input is fed to the model to analyze the corresponding perturbation impact on the model prediction and derive the activation map weight accordingly. This process is performed for all activation maps extracted in Phase $1$, where the final relevance map is obtained through a weighted combination of the activation maps.

Let $l$ be the intermediate convolutional layer with $D$ channels, where its corresponding normalized upsampled activation maps are denoted by $\bm{A}_l$ = [$\bm{A}_l^1$, $\bm{A}_l^2$, $\dots$ $\bm{A}_l^D$]. The output {\acp{LLR}} of the considered DL-based JCESD model is given by $\bm{L} \text{ = }f(\bm{Z})$. The contribution associated with each  feature map $\bm{A}_l^d$ is defined as  $\bm{L}_{l,b}^d = f(\bm{Z}\odot\bm{A}_l^d)$, where $\odot$ denotes the Hadamard product. The sigmoid function is applied to $L_{l,b}^d$ to obtain bit probabilities $P_{l,b}^d$, which estimates the probability of the $b$-th bit being 1 or 0. 

%
The model uncertainty of the masked forward pass is quantified using the bitwise Shannon entropy (${E}_{l,b}^d$) \cite{ali2023shannon},
defined as:
\begin{equation}
    {E}_{l,b}^d =
    -{P}_{l,b}^d\log_2({P}_{l,b}^d)
    -(1-{P}_{l,b}^d)\log_2(1-{P}_{l,b}^d),
\end{equation}
where $b \in \{1, \dots, B\}$ and $B$ denotes the total number of bits associated with the activation map.

Unlike Score-CAM, which directly uses the magnitude of $L_{l,b}^d$ as the activation-based contribution without accounting for uncertainty induced by Doppler shifts and multipath effects, the proposed X-CEED framework incorporates bitwise uncertainty into feature-map relevance estimation. Specifically, the bitwise certainty is defined as the complement of the entropy ($1 - E_{l,b}^d$) to measure confidence in each estimated bit, and is aggregated over all $B$ bits to obtain the relevance score:
\begin{equation}
{C}_{l}^{d} = \sum_{b=1}^{B}\left[1 - {E}_{l,b}^d \right],
\end{equation}
where ${C}_{l}^{d}$ denotes the relevance score of the proposed X-CEED framework.

Finally, the X-CEED input relevance map $\bm{V}^{\prime}_{\text{X-CEED}} \in\real^{T\times K\times 2J} $, $J$ denotes the number of inputs and the relevance is obtained by a weighted linear combination of the activation maps followed by a ReLU function, such that:
\begin{equation}
    \bm{V}^{\prime}_{\text{X-CEED}} = \text{ReLU}\left(\sum_{d = 1}^{D} \alpha_{l}^d \bm{A}_l^d\right), ~~ \alpha_{l}^d =\frac{e^{C_{l}^d}}{\sum_{d}e^{C_{l}^d}}.
\end{equation}

$\alpha_{l}^d$ denotes the normalized relevance score of each $\bm{A}_l^d$. We note that $\bm{V}^{\prime}_{\text{X-CEED}} \in\real^{T\times K\times 2J} $ relevance map corresponding to the concatenated real and imaginary input components is averaged pairwise along the feature dimension to yield the final relevance map $\bm{V}_{\text{X-CEED}} \in\real^{T\times K\times J}$.
To perform further architectural optimization, the $\bm{V}_{\text{X-CEED}}$, the weights ${\alpha}_{d}$, and their corresponding feature maps $\bm{A}_l$ derived by the proposed X-CEED framework are exploited to filter the relevant model inputs, kernels, and layers. Hence, the overall computational complexity of the DL-based JCESD model is reduced while maintaining its performance.

\subsection{The Proposed X-CEED Structural Optimization}

The X-CEED-based input optimization aims to identify the most relevant inputs between $\bm{X}_p$ and $\hat{\bm{H}}_p$, while $\bm{Y}$ is retained as it provides strictly necessary information for bit detection. Specifically, the framework evaluates the average relevance score $W_{\rho}$ of $\bm{X}_p$ and $\hat{\bm{H}}_p$ of the baseline model $\mathcal{U}$ across the pilot symbol of $K_p$ and discards the one with the lower score, such that:

\begin{equation}
 W_{\rho} = \frac{1}{K_p} \sum_{q = 1}^{K_p} \bm{V}_{\text{X-CEED}}^{\rho} [q],~~ \rho \in \{\bm{X}_p, \hat{\bm{H}_p}\}.
\end{equation}

This targeted input pruning guarantees that using the optimized inputs preserves the BER and throughput performance of the baseline model $\mathcal{U}$ with full inputs.

Further architectural optimization is performed in two sequential phases. First, we iteratively optimize the CNN kernels for each layer $l \in \{1, \dots, L\}$ by directly evaluating the weights $\bm{\alpha}_{l}^d$ = $ [\alpha_{l}^1,  \ldots,\alpha_{l}^D],$ $d\in \{1, \dots, D\} $ of their corresponding feature maps $\bm{A}_l$ computed in 9. For the $l$-th layer, the optimal kernel pruning percentile $p^{*}_{l}$ is determined by:

\begin{equation}
\begin{aligned} p^{*}_{l} &= \arg\min_{p_{l} \in \mathcal{P}} \Phi\!\left( \mathcal{Q}_{l}({\bm{Z}}^*, \bm{F}_{l}\odot \bm{M}_{l}(p_{l})) \right),\\ &\text{s.t. } [\bm{M}_{l}(p_{l})]_d = \mathbb{I}({\alpha}_{l}^d \ge \mathrm{Percentile}({\bm\alpha_{l}}, p_{l})),
\\ 
&\quad\quad \mathrm{BER}(\mathcal{Q}_{l}) \le \mathrm{BER}(\mathcal{U}), R(\mathcal{Q}_{l}) \ge R(\mathcal{U}), 
\end{aligned}
\end{equation}

where $\Phi$ denotes the loss function, $R$ denotes the throughput. For each layer $l$, the intermediate model $\mathcal{Q}_{l}$ utilizes the optimized inputs ${\bm{Z}}^{*}$ selected according to (10), the previously pruned kernels from preceding layers, and the current layer's pruned kernels $\bm{F}_{l}^{*} = \bm{F}_{l} \odot \bm{M}_{l}(p_{l}^{*})$.
 The binary mask $\bm{M}_{l}$ is generated via the indicator function $\mathbb{I}(\cdot)$, retaining kernels whose score exceeds the $p_{l}^{*}$ percentile threshold. The search space for the kernel pruning threshold is defined as:
\begin{equation}
\mathcal{P} = \left\{p_{l} \in \mathbb{Z}\;\middle\vert{}\;0 \le p_{l} \le p_{l,\max}, \; p_l = n_l\Delta p_l \right\},
\end{equation}
where $\Delta p_l$ represents the step size of the corresponding step indices $n_l$. Since (11) is non-convex, the optimal percentile is determined empirically using 
a grid search with $\Delta p_l = 10$, retraining $\mathcal{Q}_{l}$ for each $p_l$. Finally, the BER and Throughput constraints ensure that the optimized model $\mathcal{Q}_{l}$ must preserve the performance of the baseline model $\mathcal{U}$.

After iteratively pruning the kernels across all $L$ layers, the proposed X-CEED framework optimizes the overall CNN architecture by pruning entire layers based on percentile thresholding of their layer-wise importance. The relevance score for the $l$-th layer $S_l$ is calculated by averaging the $\bm{C}_{l}^d$ scores across its $D$ feature maps, such as:


\begin{equation}
S_l = \frac{1}{D}\sum_{d=1}^{D}C_{l}^d. 
\end{equation}

The optimal layer pruning percentile $q_{l}^{*}$ is then obtained by solving:
\begin{equation}
\begin{aligned}
q_l^{*} &= \arg\min_{q_l \in \mathcal{Q}} \Phi\!\left(\mathcal{Q}_{\mathrm{opt}}(\bm{Z}^*, \bm{F}^*, \bm{l}\odot \bm{g}_l(q_l))\right),\\ &\text{s.t. } \bm{g}_l(q_l) = \mathbb{I}(S_l \ge \mathrm{Percentile}(\bm{s}_l, g_l)), \hspace{3mm}g_{l}\in \mathcal{G},\\ &\quad\quad \mathrm{BER}(\mathcal{Q}_{\mathrm{opt}}) \le \mathrm{BER}(\mathcal{U}), R(\mathcal{Q}_{\mathrm{opt}}) \ge R(\mathcal{U}), 
\end{aligned}
\end{equation}
where $\bm{s}_l$ is the set of the averaged layer-wise relevance scores for all layers, and $\bm{g}_l$ is the corresponding global binary mask. $\bm{l}^{*} = \bm{l} \odot \bm{g}_l(q_l^{*})$ represents the optimized layers, yielding the final fully optimized model $\mathcal{Q}_{\mathrm{opt}}$. Here, $\bm{F}^*$ denotes the collectively optimized kernels from the kernel optimization phase. Similarly to the first phase, the performance preservation relative to the baseline model $\mathcal{U}$ is strictly enforced. The search space for the layer pruning threshold is defined as follows:
\begin{equation}
\mathcal{G} = \left\{g_l \in \mathbb{Z}\;\middle\vert{}\;0 \le g_l \le g_{l,\max}, \; g_l = n_l\Delta g_l \right\}.
\end{equation}

The optimal layer-pruning percentile is selected empirically, as performed for the kernel-pruning in (11) and (12).

\begin{figure}[t]
     \centering  \includegraphics[width=0.5\textwidth]{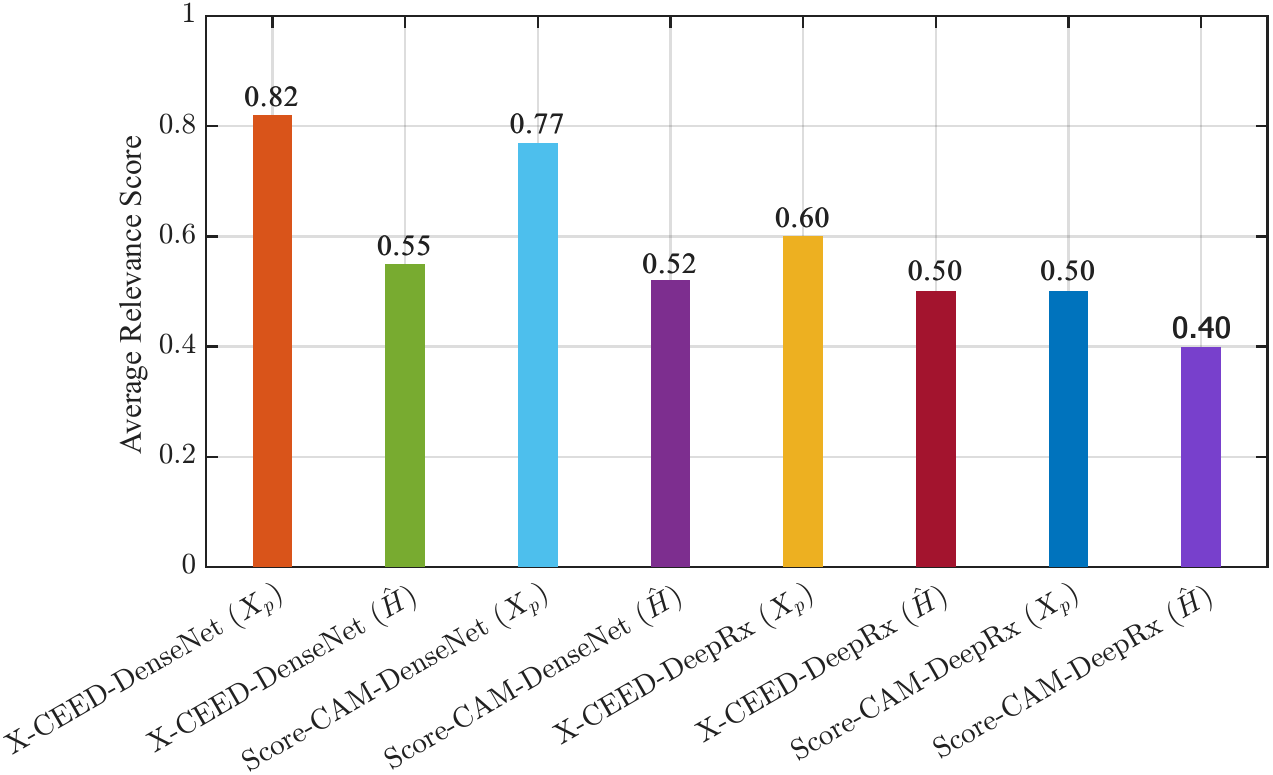}     
     \label{XAI1}
     \caption{Average input relevance score of DL-based JCESD models based on XAI-based optimization.}
\end{figure}

\section{Simulation Results}

The simulations are performed using 5G NR {\ac{SISO}}-{\ac{OFDM}} {\ac{PUSCH}} simulations. DeepRx and DenseNet JCESD models are optimized using the proposed X-CEED framework and the Score-CAM XAI method \cite{wang2020score}. The dataset consists of $30\times 10^3$ samples, with $80\%$ for training and $20\%$ for testing. The dataset is generated through MATLAB-Pytorch co-execution. Both DeepRx and DenseNet models are trained using \ac{CDL}-(B, C, D) and \ac{TDL}-(B, C, D) channel models with {\ac{SNR}s} from $-4$ to $32$ dB, Doppler shifts of $0$-$500$ Hz, and delay spreads of $10$-$300$ ns. Additionally, we consider numerology $0$ with $312$ subcarriers, 16-QAM modulation, and a code rate of $658/1024$.  During testing, we evaluated the models on the unseen TDL-E channel with QPSK modulation, a Doppler shift of 250 Hz, a delay spread of 100 ns, and {\ac{SNR}} values from 0 to 15 dB.

\begin{figure*}[t]
    \centering
    \includegraphics[width=1\linewidth]{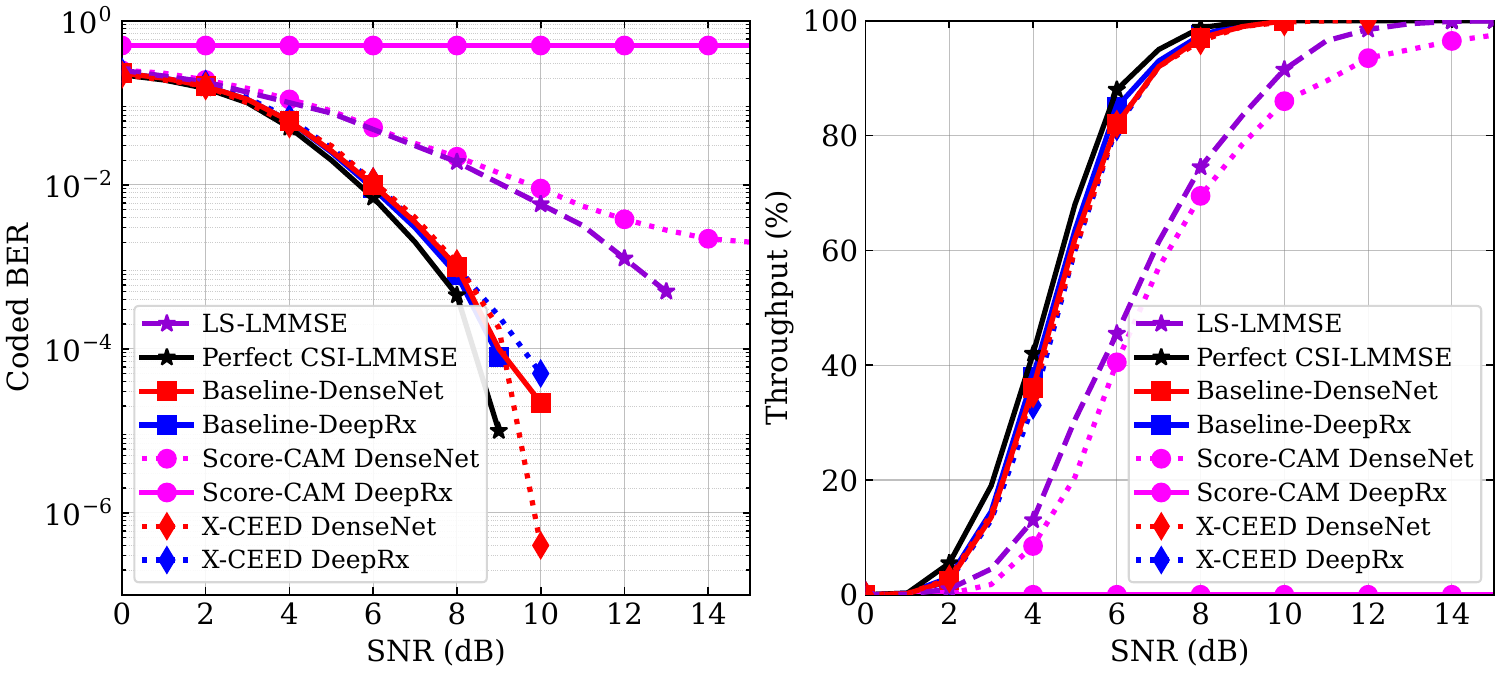}
    \caption{BER and throughput performance of DL-based and XAI-assisted optimized JCESD schemes.}
    \label{fig:placeholder}
\end{figure*}

To evaluate and identify the most effective DL-based JCESD model, we employ the DMRS relevance score as a trust metric. As illustrated in Figure 3, the proposed X-CEED framework assigns the highest $\bm{X}_p$ relevance score, $0.82$, for the DenseNet architecture, compared to $0.60$ $\bm{X}_p$ relevance for the DeepRx model. This higher trust ensures that the DenseNet architecture is more efficient in performing the JCESD task than the DeepRx model. Furthermore, X-CEED outperforms Score-CAM in interpretability resolution by assigning higher relevance to DMRS symbols. A similar trend is observed for the relevance scores of the estimated channel $\bm{\hat{H}}_p$, where lower relevances are assigned. These consistent relevance scores demonstrate that the proposed X-CEED framework provides more reliable interpretations of DL-based JCESD models. Consequently, we consider only the received signal grid  $\bm{Y}$ and $\bm{X}_p$ as inputs to the DL-based JCESD models.

Figure 4 illustrates the coded {\ac{BER}} and throughput performance of conventional \ac{LMMSE}, Baseline \ac{DL}-based, and XAI-assisted \ac{JCESD}. The X-CEED assisted DeepRx and DenseNet models achieve comparable throughput to the Perfect CSI-LMMSE receiver and their baseline DeepRx and DenseNet schemes. Furthermore, the proposed X-CEED scheme outperforms both the Score-CAM-DenseNet and conventional LS-LMMSE schemes by up to 3 dB gain in terms of SNR to achieve $80\%$ of throughput. In addition, Score-CAM-DenseNet demonstrates superior performance compared with Score-CAM-DeepRx, which can be attributed to the enhanced feature preservation capability of the DenseNet architecture relative to the residual network employed in DeepRx. 

In terms of coded BER, Figure 4  shows that the proposed X-CEED-assisted JCESD exhibits a pronounced waterfall behavior, achieving a coded BER of $10^{-3}$ at an SNR of 8 dB. This corresponds to an SNR gain of 4.5 dB over the LS-LMMSE based receiver and more than 6 dB gain over the Score-CAM-DenseNet framework, while performing close to the ideal Perfect CSI-LMMSE performance bound. Furthermore, X-CEED-DeepRx and DenseNet schemes achieve BER performance similar to that of their baseline DeepRx and DenseNet schemes, respectively. In contrast, the Score-CAM-DeepRx framework fails to converge across the SNR range, indicating that explainability-guided pruning based on Score-CAM is not uniformly transferable across the DL-based JCESD architectures. The result demonstrates that X-CEED provides an effective performance and interpretability trade-off for \ac{DL}-based \ac{JCESD} models by filtering the most informative inputs, kernels, and layers.

\begin{table*}[t]
\renewcommand{\arraystretch}{2.3}
\setlength{\tabcolsep}{4pt}
\centering
\caption{XAI-assisted architectural complexity reduction of the DL-based JCESD schemes.}
\begin{tabular}{|c|c|c|c|c|c|c|}
\hline
 Model & Method  & Input & Layers & Kernels & FLOPs & FLOPs Red (\%)  \\ \hline
 \multirow{3}{*}{DenseNet} & Baseline & 3 & 14 & \shortstack[l]{(24, 48, 96, 24, 48, 96, 48, 96,  192, 48, 96, 192, 48, B)} & 3.33G & --  \\ \cline{2-7}
 & Score-CAM &  2 & 13 & \shortstack[l]{(12, 12, 12, 12, 12, 24, 12, 12, 24, 12, 12, 12, B)} & 121.52M & 96.35\% \\ \cline{2-7}
 & X-CEED &  2 & 9 & (24, 48, 96, 48, 96, 48, 48, 48, B) & 994.45M & 70.13\%  \\ \hline
 \multirow{3}{*}{DeepRx} & Baseline & 3 & 13 & (64,64,64,128,128,256,256,256,128,128,64,64, B) & 10.69G & -- \\ \cline{2-7}
 & Score-CAM & 2 & 12 & (8, 8, 8, 4, 4, 2, 4, 2, 2, 2, 2, B) & 25.352M & 99.76\%  \\ \cline{2-7}
 & X-CEED   & 2 & 9 & (64, 64, 64, 64, 64, 32, 64, 128, B) & 1.46G & 86.34\%  \\ \hline
\end{tabular}
\par\vspace{4pt}
\footnotesize
\end{table*}


The proposed X-CEED framework outperforms Score-CAM by efficiently pruning irrelevant layers and kernels while achieving the same complexity of $\mathcal{O}(PDN)$, where $P$ is the number of trainable parameters, $D$ denotes the number of channels in the target layer, and $N = T \times F$ is the resource-grid size. This improvement stems from its bounded {\ac{BCE}}-based certainty score, which prevents excessively large LLR magnitudes from dominating the relevance estimation. Consequently, feature maps are weighted more effectively according to their contribution to confident bit decisions across the resource grid. Furthermore, Table I summarizes the architectural complexity reduction in terms of Floating Point Operations per second (FLOPs) achieved by the considered {\ac{XAI}}-assisted schemes. The baseline DenseNet and DeepRx architectures use three input channels and 14, 13 layers, respectively, resulting in 3.33 GFLOPs and 10.69 GFLOPs. By exploiting the XAI-assisted optimization, the number of inputs is reduced from 3 to 2, while less informative kernels and layers are pruned based on their respective relevance scores. The proposed X-CEED framework prunes 5 DenseNet layers and 4 DeepRx layers while preserving the {\ac{BER}} and throughput performance of their baseline architecture and reduces the FLOPs by $70.13\%$ for DenseNet and $86.34\%$ for DeepRx model. In contrast, Score-CAM prunes only 1 layer from each architecture and reduces the FLOPs by $96.35\%$ for DenseNet and $99.76\%$ for DeepRx. We note that the optimal percentiles for layer-wise kernel pruning depend on each layer. For example, in DenseNet, they vary between 50\% and 90\% for Score-CAM, and between 0\% and 75\% for the proposed X-CEED. Although Score-CAM permits higher pruning percentiles, as shown in Figure~4, it suffers from significant performance degradation due to its erroneous pruning methodology, which fails to account for bit-level uncertainty. This demonstrates the superiority of the proposed X-CEED framework, which achieves a better interpretability--performance--complexity trade-off for optimized DL-based PHY layer receiver design.

\section{Conclusion}

We propose X-CEED, a \ac{CAM}-based XAI framework that exploits a Shannon entropy uncertainty measure to jointly optimize inputs and architectures for DL-based \ac{JCESD} receivers. By suppressing noisy or low-informative inputs, kernels, and layers, the proposed X-CEED framework achieves substantial computational complexity reductions of $70.1368\%$ and $ 86.34\%$  for DenseNet and DeepRx models, respectively, while fully preserving \ac{BER} performance. Moreover, the proposed X-CEED framework outperforms the Score-CAM XAI scheme in terms of interpretability resolution. These findings establish X-CEED as an interpretable and complexity-efficient solution for reliable \ac{DL}-based \ac{PHY}-layer design. Future work will extend the proposed framework to MIMO and \ac{E2E} communication systems, integrate gradient-based XAI methodologies, and investigate the applicability of X-CEED to other \ac{DL}-based \ac{PHY}-layer applications.


{\small
\bibliographystyle{IEEEtran}
\bibliography{references}
}

\end{document}